\documentclass[aps,prl,reprint,groupedaddress,nobibnotes,amsmath,amssymb,floatfix]{revtex4-2}

\usepackage{graphicx}
\usepackage{xcolor}
\usepackage[colorlinks=true,linkcolor=blue,citecolor=blue,urlcolor=black]{hyperref}
\usepackage[figure]{hypcap}
\newcommand{\av}[1]{\left\langle #1\right\rangle}

\begin{document}
\raggedbottom

\title{Field-Resolved Terahertz Superbunching Driven by Bright Squeezed Vacuum}

\author{Xu Sun}
 \affiliation{College of Science, National University of Defense Technology, Changsha, Hunan 410073, China}
 \affiliation{National Key Laboratory of Terahertz Perception and Communication, National University of Defense Technology, Changsha, Hunan 410073, China}
 \affiliation{Hunan Key Laboratory of Extreme Matter and Applications, National University of Defense Technology, Changsha, Hunan 410073, China}

\author{Zhihui Lyu}
 \email[Contact author: ]{lvzhihui@nudt.edu.cn}
 \affiliation{College of Science, National University of Defense Technology, Changsha, Hunan 410073, China}
 \affiliation{National Key Laboratory of Terahertz Perception and Communication, National University of Defense Technology, Changsha, Hunan 410073, China}
 \affiliation{Hunan Key Laboratory of Extreme Matter and Applications, National University of Defense Technology, Changsha, Hunan 410073, China}

\author{Yuxuan Zhang}
 \affiliation{College of Science, National University of Defense Technology, Changsha, Hunan 410073, China}
 \affiliation{National Key Laboratory of Terahertz Perception and Communication, National University of Defense Technology, Changsha, Hunan 410073, China}
 \affiliation{Hunan Key Laboratory of Extreme Matter and Applications, National University of Defense Technology, Changsha, Hunan 410073, China}

\author{Mingyue Wang}
 \affiliation{College of Science, National University of Defense Technology, Changsha, Hunan 410073, China}
 \affiliation{National Key Laboratory of Terahertz Perception and Communication, National University of Defense Technology, Changsha, Hunan 410073, China}
 \affiliation{Hunan Key Laboratory of Extreme Matter and Applications, National University of Defense Technology, Changsha, Hunan 410073, China}

\author{Haizhong Wu}
 \affiliation{College of Science, National University of Defense Technology, Changsha, Hunan 410073, China}
 \affiliation{National Key Laboratory of Terahertz Perception and Communication, National University of Defense Technology, Changsha, Hunan 410073, China}
 \affiliation{Hunan Key Laboratory of Extreme Matter and Applications, National University of Defense Technology, Changsha, Hunan 410073, China}

\author{Tao Jiang}
 \affiliation{College of Science, National University of Defense Technology, Changsha, Hunan 410073, China}
 \affiliation{National Key Laboratory of Terahertz Perception and Communication, National University of Defense Technology, Changsha, Hunan 410073, China}
 \affiliation{Hunan Key Laboratory of Extreme Matter and Applications, National University of Defense Technology, Changsha, Hunan 410073, China}

\author{Jinlei Liu}
 \affiliation{College of Science, National University of Defense Technology, Changsha, Hunan 410073, China}
 \affiliation{National Key Laboratory of Terahertz Perception and Communication, National University of Defense Technology, Changsha, Hunan 410073, China}
 \affiliation{Hunan Key Laboratory of Extreme Matter and Applications, National University of Defense Technology, Changsha, Hunan 410073, China}

\author{Xiaowei Wang}
 \affiliation{College of Science, National University of Defense Technology, Changsha, Hunan 410073, China}
 \affiliation{National Key Laboratory of Terahertz Perception and Communication, National University of Defense Technology, Changsha, Hunan 410073, China}
 \affiliation{Hunan Key Laboratory of Extreme Matter and Applications, National University of Defense Technology, Changsha, Hunan 410073, China}

\author{Jing Zhao}
 \affiliation{College of Science, National University of Defense Technology, Changsha, Hunan 410073, China}
 \affiliation{National Key Laboratory of Terahertz Perception and Communication, National University of Defense Technology, Changsha, Hunan 410073, China}
 \affiliation{Hunan Key Laboratory of Extreme Matter and Applications, National University of Defense Technology, Changsha, Hunan 410073, China}

\author{Dongwen Zhang}
 \email[Contact author: ]{dwzhang@nudt.edu.cn}
 \affiliation{College of Science, National University of Defense Technology, Changsha, Hunan 410073, China}
 \affiliation{National Key Laboratory of Terahertz Perception and Communication, National University of Defense Technology, Changsha, Hunan 410073, China}
 \affiliation{Hunan Key Laboratory of Extreme Matter and Applications, National University of Defense Technology, Changsha, Hunan 410073, China}

\author{Zengxiu Zhao}
 \email[Contact author: ]{zhaozengxiu@nudt.edu.cn}
 \affiliation{College of Science, National University of Defense Technology, Changsha, Hunan 410073, China}
 \affiliation{National Key Laboratory of Terahertz Perception and Communication, National University of Defense Technology, Changsha, Hunan 410073, China}
 \affiliation{Hunan Key Laboratory of Extreme Matter and Applications, National University of Defense Technology, Changsha, Hunan 410073, China}

\date{\today}
\begin{abstract}
The photon-number fluctuations of bright squeezed vacuum (BSV) can strongly influence the yield and photon statistics of nonlinear optical processes.
Here, we investigate how these fluctuations manifest themselves in both the photon statistics and the electric-field waveforms of terahertz (THz) pulses generated by optical rectification of BSV.
Using single-shot electro-optic sampling, we reconstruct the electric-field waveform of each THz pulse.
As the pump bunching increases, the THz second-order intensity correlation function $g_T^{(2)}$ rises from 1.5 to 11.3 and is broadly consistent with predictions from the second- and fourth-order photon-number moments of the pump.
Substantial changes in THz bunching are observed even at nearly constant mean peak field.
In the most strongly bunched ensemble, the pulses in the top 0.1\% by peak field have a mean peak field 10.4 times the ensemble mean.
After amplitude normalization and temporal alignment, THz waveforms remain highly similar within each ensemble.
Single-shot measurements further resolve femtosecond-scale relative delays and indicate residual spectral-phase variations at high fields.
The ability to control photon statistics and resolve individual electric-field waveforms opens a route to investigating the role of rare high-field events in nonlinear THz spectroscopy.
\end{abstract}

\maketitle

Terahertz (THz) electric fields drive low-frequency collective modes~\cite{Matsunaga2013Higgs} and subcycle carrier dynamics in solids~\cite{Chai2018}. Intense THz fields can induce ferroelectricity~\cite{Li2019} and generate harmonics through dynamical Bloch oscillations~\cite{Schubert2014}. These nonlinear processes critically depend on the threshold field strength whereas rare high-field shots can dominate the ensemble average. Comparing such ensembles requires a source with a broad peak-field distribution such as bright squeezed vacuum (BSV) and a way to measure individual pulses. Single-shot electro-optic sampling provides the latter by measuring the electric field of each pulse, from which the mean and distribution of the THz photon number follow~\cite{Shan2000,Jiang1998}.

Quantum light can alter photon-number statistics at the point of generation. BSV generated by high-gain parametric down-conversion has a vanishing mean optical field and a broad photon-number distribution~\cite{Iskhakov2012,Chekhova2015,Quesada2022,Manceau2019Pareto}. The photon statistics of BSV affect the mean yield of multiphoton and strong-field processes~\cite{Spasibko2017,Jiang2026}. At fixed mean intensity, the statistics of BSV-driven high harmonics depend on the pump statistics~\cite{Rasputnyi2024}, as in second-harmonic generation~\cite{QuSingh1995}. Quantum light can also imprint photon bunching on harmonic sidebands~\cite{Lemieux2025,Lyu2026Quantum}, and theory predicts both modified harmonic spectra~\cite{Gorlach2023,EvenTzur2024HHG} and BSV-assisted THz emission from laser-induced plasmas~\cite{Wang2026THz}. Electro-optic sampling has resolved subcycle intensity and vacuum-field correlations~\cite{Benea2016,Benea2019,Benea2025}, and a paraxial quantum theory describes direct sampling of the vacuum~\cite{Moskalenko2015VacuumEOS}. 

In optical rectification, pairs of optical frequency components mix to generate a second-order polarization at their difference frequency, $\omega_{\mathrm{THz}}=\omega_1-\omega_2$, so a common optical carrier phase cancels within each shot~\cite{Bass1962,Hauri2011,Schneider2006,Schneider2006OE}. In the time domain, the rectified polarization tracks the pump intensity envelope, $P_{\mathrm{OR}}^{(2)}(t)\propto I_p(t)$. Optical rectification can therefore produce a nonzero mean THz field even though the mean optical field of BSV vanishes. In the undepleted-pump approximation, the THz field amplitude scales linearly with pump pulse energy for a fixed pump profile~\cite{Schneider2006}. Under the same fixed-profile approximation and neglecting saturation, the THz photon number therefore scales quadratically with the pump photon number, $N_T\propto N_p^2$, making THz bunching sensitive to the second- and fourth-order intensity correlations of the pump light~\cite{Spasibko2017}.

In this Letter, we generate THz pulses by optical rectification of BSV and record their electric fields by single-shot electro-optic sampling. The THz pulses exhibit superbunching. Their second-order intensity correlation function $g_T^{(2)}$ reaches 11.3 in the most strongly bunched ensemble, well above the thermal value of 2, where the pulses in the top 0.1\% by peak field have a mean peak field 10.4 times the ensemble mean.

\begin{figure}[!tbp]
\includegraphics[width=\columnwidth]{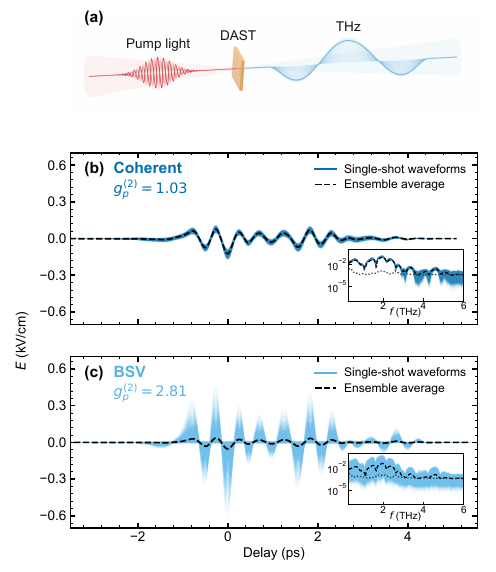}
\caption{Single-shot THz waveforms and spectra.
	(a) Schematic of THz generation by optical rectification in DAST.
	(b) Coherent pump ($g_p^{(2)}=1.03$, $\av{U_p}=0.47~\mu$J).
	(c) BSV pump ($g_p^{(2)}=2.81$, $\av{U_p}=0.38~\mu$J).
	Blue traces show single-shot THz electric-field waveforms and their corresponding amplitude spectra (insets, in arbitrary units).
	Black dashed lines indicate the ensemble averages.
	Dotted lines indicate the noise floor.}

\label{fig:shots}
\end{figure}

BSV pulses near 1600~nm are generated by high-gain, frequency-degenerate type-I parametric down-conversion in a 3-mm-thick, $19.8^\circ$-cut $\beta$-barium borate (BBO) crystal~\cite{Rasputnyi2024}.
The crystal is pumped in a double-pass configuration by an 800-nm Ti:sapphire laser (35~fs, 1~kHz).
The second-order intensity correlation function $g_p^{(2)}$ of the BSV is tuned from 1.14 to 2.81 by varying the pump power incident on the BBO crystal~\cite{Jiang2026}.
A fraction of the BSV beam is directed to a spectrometer for single-shot spectral measurements.
An attenuator controls the mean pulse energy of the remaining beam.
As illustrated in Fig.~\ref{fig:shots}(a), the BSV pulses are focused into a 0.9-mm-thick crystal of 4-\textit{N,N}-dimethylamino-4$^{\prime}$-\textit{N}$^{\prime}$- methylstilbazolium tosylate (DAST) to generate THz radiation by optical rectification~\cite{Zhang1992,Han2000,Schneider2006,Schneider2006OE}.
For comparison, coherent pulses near 1600~nm from an optical parametric amplifier replace the BSV in the same THz generation and detection setup.

Single-shot electro-optic sampling is performed using a reflective echelon mirror that maps time onto space~\cite{Minami2013}.
The 800-nm probe and THz pulses overlap in a 0.5-mm-thick ZnTe crystal~\cite{Wu1995}.
To enhance the detection sensitivity, we measure the difference between probe signals at opposite phase offsets~\cite{Asai2021}.
We developed a dual-camera detection scheme to record both signals simultaneously and reconstruct the electric-field waveform of each THz pulse.
Approximately $10^4$ single-shot THz waveforms are acquired for each pump condition.

The single-shot THz waveforms in Fig.~\ref{fig:shots}(b) nearly overlap under coherent excitation. With BSV excitation, the waveforms in Fig.~\ref{fig:shots}(c) span a much wider range of amplitudes. Rare pulses reach about 0.6~kV/cm, roughly ten times the mean peak field of the BSV ensemble. The pulses retain a common dominant polarity, and the ensemble-averaged field remains oscillatory.

To quantify the pulse-to-pulse fluctuations, we determine the pump and THz photon numbers from their respective single-shot spectra. We obtain $N_p$ from the pump spectra calibrated with the mean pulse energy and calculate \mbox{$N_T=\int_{\mathcal{B}} U_T(f)/(hf)\,df$} from the THz pulse energy spectrum $U_T(f)$ over the 0.3--3~THz band $\mathcal{B}$~\cite{Sun2009,LloydHughes2025}. The THz estimate uses an effective beam area of $0.5~\mathrm{mm}^2$ and excludes energy outside $\mathcal{B}$. In the large-photon-number limit ($\av{N_p}\sim 10^{12}$ and $\av{N_T}\sim 10^8$) with negligible background, the second-order intensity correlation functions reduce to~\cite{Glauber1963PhotonCorrelations}
\begin{equation}
g_i^{(2)}\simeq\frac{\av{N_i^2}}{\av{N_i}^2},\qquad i=p,T.
\label{eq:g2}
\end{equation}
Under coherent excitation, we obtain $g_T^{(2)}\approx 1.04$, close to the coherent-state value of unity. Values exceeding the single-mode thermal value of 2 correspond to superbunching.

\begin{figure}[!tbp]
\includegraphics[width=\columnwidth]{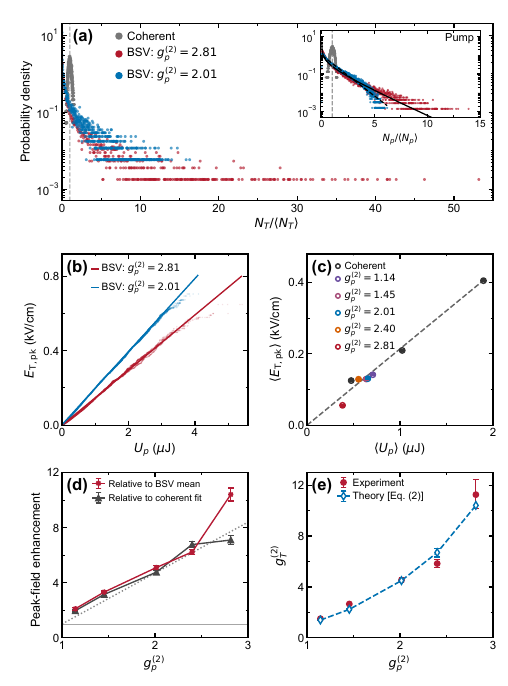}
\caption{THz photon statistics and peak-field enhancement.
(a) Distributions of mean-normalized THz and pump (inset) photon numbers. Vertical dashed lines mark the means.
Black curves show gamma models for the BSV pump.
THz photon-number estimates assume an effective beam area of $0.5~\mathrm{mm}^2$.
(b) Quantile--quantile plot of THz peak field versus pump pulse energy.
The peak field $E_{T,\mathrm{pk}}$ is the maximum of $|E(t)|$ within a fixed main-lobe window.
Solid lines are linear fits.
(c) Mean THz peak field versus mean pump energy.
The dashed line is a fit through the origin for coherent excitation.
Error bars show the standard deviation of mean peak fields across four nonoverlapping subsets.
(d) Mean peak field of the pulses in the top $0.1\%$ by peak field, normalized to the BSV ensemble mean (red) or the coherent fit in (c) at the same mean pump energy (gray).
Error bars show the sample standard deviation of these normalized peak fields, describing their spread rather than the uncertainty of the mean.
The dotted line is a linear fit to the gray triangles through $(1,1)$.
(e) Measured $g_T^{(2)}$ (filled circles) and theoretical values from Eq.~\eqref{eq:moment} (open diamonds).
Error bars indicate 95\% confidence intervals from acquisition-batch bootstrap resampling.}

\label{fig:stats}
\end{figure}

The distribution of the normalized THz photon number $N_T/\av{N_T}$ in Fig.~\ref{fig:stats}(a) peaks sharply near unity under coherent excitation. For $g_p^{(2)}=2.01$ and 2.81, the distributions under BSV excitation exhibit extended upper tails, with individual THz pulses containing up to 16 and 53 times the respective mean photon numbers. The corresponding pump photon-number distributions (inset) also broaden with increasing pump bunching but remain considerably narrower. Within each ensemble, the quadratic-scaling approximation gives $N_T/\av{N_T}=(N_p/\av{N_p})^2/g_p^{(2)}$, amplifying relative photon-number fluctuations as in BSV-driven optical harmonic generation~\cite{Manceau2019Pareto}.

To relate these fluctuations to the THz peak field, we compare
pump pulse-energy and THz peak-field distributions in Fig.~\ref{fig:stats}(b). The relation is approximately linear over the central range, although some of the highest quantiles fall below the fits. For $g_p^{(2)}=2.01$ and 2.81, the fitted slopes are approximately 0.20 and $0.15~\mathrm{(kV/cm)}/\mu\mathrm{J}$, respectively, close to the corresponding ratios $\av{E_{T,\mathrm{pk}}}/\av{U_p}$ in Fig.~\ref{fig:stats}(c).

The linear fit for coherent excitation in Fig.~\ref{fig:stats}(c) allows comparison at equal mean pump energies. Figure~\ref{fig:stats}(d) shows that the peak-field enhancement of the pulses in the top 0.1\% by peak field increases with pump bunching, whether normalized to the BSV ensemble mean or to the fitted mean peak field under coherent excitation. At $g_p^{(2)}=2.81$, the mean THz peak field lies below the linear fit extrapolated to $0.38~\mu\mathrm{J}$. Yet the pulses in the top 0.1\% by peak field have a mean peak field of $0.58~\mathrm{kV/cm}$, 10.4 times the ensemble mean and 7.1 times the extrapolated value.

The THz second-order intensity correlation function $g_T^{(2)}$ in Fig.~\ref{fig:stats}(e) rises from 1.5 to 11.3 as $g_p^{(2)}$ increases from 1.14 to 2.81.
The pump and THz intensity correlations obey the same relation as in second-harmonic generation~\cite{Spasibko2017},
\begin{equation}
	g_{T,\mathrm{th}}^{(2)}=\frac{\av{N_p^4}}{\av{N_p^2}^2}
	\simeq\frac{g_p^{(4)}}{\left[g_p^{(2)}\right]^2}.
	\label{eq:moment}
\end{equation}
The theoretical values of $g_T^{(2)}$ calculated from Eq.~\eqref{eq:moment} using the measured pump photon-number distributions are in good agreement with the experiments in Fig.~\ref{fig:stats}(e).
At $g_p^{(2)}=2.81$, the calculated value of 10.4 lies within the 95\% confidence interval of the measured value of 11.3.
The observed bunching is close to the value of $35/3\simeq11.7$ predicted for an ideal single-mode BSV pump in the high-gain limit~\cite{Iskhakov2012,Spasibko2017}.
The two BSV ensembles with nearly equal mean peak fields in Fig.~\ref{fig:stats}(c) exhibit markedly different photon bunching in Fig.~\ref{fig:stats}(e). At $g_p^{(2)}=1.45$ and $2.01$, the mean pump pulse energies
are 0.64 and $0.65~\mu\mathrm{J}$, respectively. The mean single-shot THz peak fields differ by less than
1\%, yet $g_T^{(2)}$ increases from 2.66 to 4.53.

\begin{figure}[!tbp]
\includegraphics[width=\columnwidth]{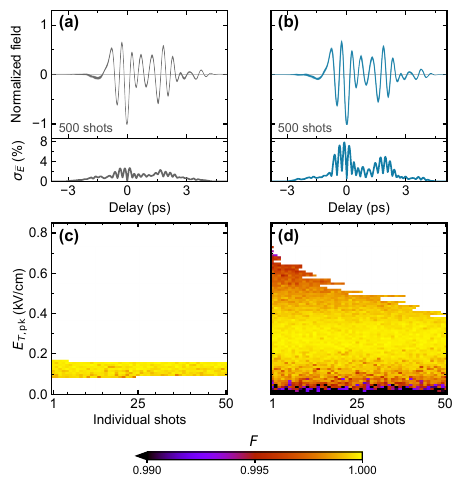}
\caption{Single-shot THz waveforms and waveform fidelity.
(a),(b) Superimposed THz waveforms under coherent
($\av{U_p}=0.47~\mu\mathrm{J}$) and BSV
($g_p^{(2)}=2.01$) excitation, respectively.
The 500 pulses in each ensemble are matched pairwise
in peak field. Each waveform is normalized to its own
peak field without time alignment.
The lower traces show the shot-to-shot standard deviation
$\sigma_{\tilde E}$ at each delay.
(c),(d) Single-shot fidelity factors $F$ under coherent
and BSV excitation, respectively, quantifying the similarity
to the corresponding ensemble-averaged waveform with
accounting for amplitude scaling and relative time shifts.
Each row displays up to 50 randomly selected shots within
a $0.01~\mathrm{kV/cm}$ peak-field interval.}
\label{fig:fidelity}
\end{figure}

The large fluctuations in THz photon number raise the question of how reproducible the THz pulse shape is from shot to shot.
Figure~\ref{fig:fidelity}(a) shows 500 single-shot THz waveforms randomly selected under coherent excitation ($\av{U_p}=0.47~\mu\mathrm{J}$).
For comparison, Fig.~\ref{fig:fidelity}(b) shows the same number of THz waveforms from the BSV ensemble at $g_p^{(2)}=2.01$, with the peak fields matched pairwise to those in Fig.~\ref{fig:fidelity}(a) to within 1\%.
Within each ensemble, the normalized waveforms largely overlap even without time alignment. As shown by the lower traces in Figs. ~\ref{fig:fidelity}(a) and ~\ref{fig:fidelity}(b), the maximum pointwise standard deviation is 2.7\% for coherent excitation and 7.8\% for BSV excitation.

Relative time shifts can contribute to the spread of the normalized waveforms even when the pulse shape is unchanged.
To quantify waveform similarity over the full peak-field range, we calculate the normalized cross-correlation function between each single-shot waveform and the corresponding ensemble-averaged waveform for relative time shifts within $\pm0.30$~ps. The maximum of this function gives the fidelity factor $F_j$~\cite{Zhang2024}, and the corresponding time shift is denoted by $\tau_j$.
Figures~\ref{fig:fidelity}(c) and \ref{fig:fidelity}(d) show the dependence of $F_j$ on the THz peak field under coherent and BSV excitation, respectively.
Despite the large amplitude fluctuations, the normalized THz waveforms remain similar within each BSV ensemble, with median fidelities ranging from 0.9924 to 0.9993. As shown in Fig.~\ref{fig:fidelity}(d), the fidelity is
highest at intermediate peak fields and decreases toward both lower and higher fields.

\begin{figure}[!tbp]
\includegraphics[width=\columnwidth]{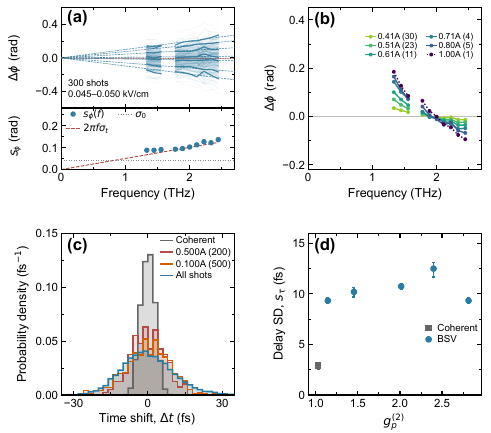}
\caption{Relative spectral phases and time shifts of THz pulses. In (a)--(c), $g_p^{(2)}=2.01$ for BSV excitation.
(a) Relative spectral phases of 300 shots with $E_j(t_0)=0.045$--$0.050$~kV/cm, referenced to a shot near the median time shift.
Thick curves highlight representative shots and dashed lines show their linear fits.
The analysis retains frequencies within 0.1--3~THz where the mean spectral amplitude exceeds 20\% of its maximum. Only frequencies above 1~THz are shown.
The lower panel shows the circular standard deviation $s_\varphi(f)$ and the fitted contributions $\sigma_0$ and $2\pi f\sigma_t$.
(b) Residual spectral phases of mean waveforms relative to that at $0.31A$, after subtraction of constant and linear terms. Waveforms are averaged over field intervals of width $0.005A$, where $A=\max\{E_j(t_0)\}$.
(c) Time-shift distributions from time-domain cross-correlation for all detected pulses under coherent (gray) and BSV (blue) excitation, and from spectral phase slopes near $0.5A$ (red) and $0.1A$ (orange) under BSV excitation.
The time shift $\Delta t$ is measured relative to the mean of each distribution.
Numbers in parentheses in (b) and (c) indicate shot counts.
(d) Standard deviation $s_\tau$ of the relative time shifts $\tau_j$ versus pump bunching $g_p^{(2)}$.
Error bars indicate 95\% confidence intervals from bootstrap resampling of acquisition batches.}
\label{fig:phase}
\end{figure}

Figure~\ref{fig:phase}(a) shows the relative spectral phases of 300 pulses under BSV excitation at $g_p^{(2)}=2.01$.
Despite their nearly equal fields at the peak of the ensemble-averaged waveform $E_j(t_0)$ , these pulses exhibit markedly different spectral phase slopes.
A time shift $\Delta t$ introduces a spectral phase shift of $-2\pi f\Delta t$~\cite{Brown2021}, and the representative slopes correspond to relative time shifts of about $\pm16$~fs. The resulting phase spread increases with frequency, as evident from the circular standard deviation $s_\varphi(f)$~\cite{Roelofs2017} in the lower panel.
For small phase fluctuations, uncorrelated timing and frequency-independent phase fluctuations contribute in quadrature,
\begin{equation}
    s_\varphi(f)=\sqrt{\sigma_0^2+(2\pi f\sigma_t)^2},
    \label{eq:jitter}
\end{equation}
where $\sigma_0$ denotes the frequency-independent phase spread. The fit yields a relative time spread of
$\sigma_t\approx8$~fs and indicates that relative time shifts account for most of the phase variance over the frequency bands.

At different field amplitudes, however, the amplitude-binned mean THz waveforms exhibit residual spectral-phase differences beyond those associated with a pure time shift.
Figure~\ref{fig:phase}(b) shows the residual spectral phases relative to the mean waveform at $0.31A$, where $A=\max\{E_j(t_0)\}$.
At the low-frequency end of each band, the residual phase generally increases in magnitude with increasing field amplitude.
Such phase variations may reflect the multimode nature of BSV.
In high-gain parametric down-conversion, the mean populations of the Schmidt modes depend nonlinearly on the parametric gain~\cite{Sharapova2018}.
Their relative populations can fluctuate from pulse to pulse, altering the temporal intensity envelope.
Single-shot measurements of BSV have revealed variations in spectral mode content and pulse duration~\cite{Kern2026}.
Changes in the pump intensity envelope can modify the spectral phase of the rectified THz field~\cite{Schneider2006}, with possible additional contributions from intensity-dependent propagation in DAST~\cite{Gollner2021}.

Figure~\ref{fig:phase}(c) shows a broader distribution of relative time shifts near $0.1A$ than near $0.5A$
under BSV excitation. Linear fits to the relative spectral phases yield standard deviations of 8.7 and
6.6~fs, respectively, both comparable to $\sigma_t\approx8$~fs in Fig.~\ref{fig:phase}(a).
The lower signal-to-noise ratio at $0.1A$ may contribute to this difference.

For all detected pulses, the relative time shifts $\tau_j$ obtained by time-domain cross-correlation exhibit a larger spread under BSV excitation than under coherent excitation.
As shown in Fig.~\ref{fig:phase}(d), the time-shift standard deviation $s_\tau$ ranges from 9.3 to 12.5~fs for $g_p^{(2)}=1.14$--$2.81$, compared with 2.9~fs under coherent excitation.
The enhanced THz timing fluctuations under BSV excitation may originate in part from the temporal structure of the pump pulse. Recent subcycle measurements of BSV have resolved temporally
localized bursts with shot-to-shot fluctuations in their emission times~\cite{GholamMirzaei2026}.

In conclusion, our measurements connect the photon-number fluctuations of bright squeezed vacuum with the temporal structure of its rectified terahertz output.
The measured $g_T^{(2)}$ tracks the pump-statistics trend as the pump conditions vary, yet grows appreciably even when the mean peak field is almost unchanged.
After amplitude normalization and arrival-time alignment, most pulses exhibit highly similar waveforms within each ensemble.
Beyond the intensity correlations, the analysis resolves femtosecond-scale relative delays and points to spectral-phase residuals at high fields beyond those expected from a pure time shift.
Joint selection by peak amplitude and arrival time should therefore make it possible to target the strongest events in future strong-field experiments.

\bigskip
\textit{Acknowledgments}---%
This work was supported by the National Natural Science Foundation of China (Grant Nos.~12595341, 12234020, U25D8002, 12374263 and 12595344). We thank Shuzhen Fan (Shandong University) for providing the DAST crystal used in this work and acknowledge the use of DeepSeek (DeepSeek-V4.1-Flash-1214) for proofreading and language polishing of the manuscript. All AI-generated text was carefully reviewed and edited by us to ensure accuracy.

\bigskip
X.~S. and Z.~L. contributed equally to this work.

\bigskip
\textit{Data availability}---%
Data and code are available on request.

\bibliography{manuscript}

@article{Li2019,
  author = {Li, X. and Qiu, T. and Zhang, J. and Baldini, E. and Lu, J. and Rappe, A. M. and Nelson, K. A.},
  title = {Terahertz field-induced ferroelectricity in quantum paraelectric {SrTiO3}},
  journal = {Science},
  volume = {364},
  pages = {1079},
  year = {2019},
  doi = {10.1126/science.aaw4913}
}

@article{Schubert2014,
  author = {Schubert, O. and Hohenleutner, M. and Langer, F. and Urbanek, B. and Lange, C. and Huttner, U. and Golde, D. and Meier, T. and Kira, M. and Koch, S. W. and Huber, R.},
  title = {Sub-cycle control of terahertz high-harmonic generation by dynamical {Bloch} oscillations},
  journal = {Nat. Photonics},
  volume = {8},
  pages = {119},
  year = {2014},
  doi = {10.1038/nphoton.2013.349}
}

@article{Chai2018,
  author = {Chai, X. and Ropagnol, X. and Raeis-Zadeh, S. M. and Reid, M. and Safavi-Naeini, S. and Ozaki, T.},
  title = {Subcycle terahertz nonlinear optics},
  journal = {Phys. Rev. Lett.},
  volume = {121},
  pages = {143901},
  year = {2018},
  doi = {10.1103/PhysRevLett.121.143901}
}

@article{Shan2000,
  author = {Shan, J. and Weling, A. S. and Knoesel, E. and Bartels, L. and Bonn, M. and Nahata, A. and Reider, G. A. and Heinz, T. F.},
  title = {Single-shot measurement of terahertz electromagnetic pulses by use of electro-optic sampling},
  journal = {Opt. Lett.},
  volume = {25},
  pages = {426},
  year = {2000},
  doi = {10.1364/OL.25.000426}
}

@article{QuSingh1995,
  author = {Qu, Yujiang and Singh, Surendra},
  title = {Measurements of photon statistics in second-harmonic generation},
  journal = {Phys. Rev. A},
  volume = {51},
  number = {3},
  pages = {2530--2536},
  year = {1995},
  doi = {10.1103/PhysRevA.51.2530}
}

@article{Spasibko2017,
  author = {Spasibko, K. {\relax Yu}. and Kopylov, D. A. and Krutyanskiy, V. L. and Murzina, T. V. and Leuchs, G. and Chekhova, M. V.},
  title = {Multiphoton effects enhanced due to ultrafast photon-number fluctuations},
  journal = {Phys. Rev. Lett.},
  volume = {119},
  pages = {223603},
  year = {2017},
  doi = {10.1103/PhysRevLett.119.223603}
}

@article{Jiang2026,
  author = {Jiang, Z. and Pan, S. and Chen, J. and Zhu, M. and Zhao, C. and Wang, Y. and Zhang, R. and Lu, J. and Han, L. and Xiong, S. and Wu, D. and Li, W. and Jiang, S. and Ni, H. and Wu, J.},
  title = {Nonlinear atomic tunnelling boosted by bright squeezed vacuum},
  journal = {Nature},
  volume = {654},
  pages = {356},
  year = {2026},
  doi = {10.1038/s41586-026-10485-9}
}

@article{Iskhakov2012,
  author = {Iskhakov, T. {\relax Sh}. and P{\'{e}}rez, A. M. and Spasibko, K. {\relax Yu}. and Chekhova, M. V. and Leuchs, G.},
  title = {Superbunched bright squeezed vacuum state},
  journal = {Opt. Lett.},
  volume = {37},
  pages = {1919},
  year = {2012},
  doi = {10.1364/OL.37.001919}
}

@article{Chekhova2015,
  author = {Chekhova, M. V. and Leuchs, G. and {\.{Z}}ukowski, M.},
  title = {Bright squeezed vacuum: Entanglement of macroscopic light beams},
  journal = {Opt. Commun.},
  volume = {337},
  pages = {27},
  year = {2015},
  doi = {10.1016/j.optcom.2014.07.050}
}

@article{Quesada2022,
  author = {Quesada, N. and Helt, L. G. and Menotti, M. and Liscidini, M. and Sipe, J. E.},
  title = {Beyond photon pairs---nonlinear quantum photonics in the high-gain regime: a tutorial},
  journal = {Adv. Opt. Photon.},
  volume = {14}, pages = {291}, year = {2022},
  doi = {10.1364/AOP.445496}
}

@article{Gorlach2023,
  author = {Gorlach, A. and Tzur, M. E. and Birk, M. and Kr{\"{u}}ger, M. and Rivera, N. and Cohen, O. and Kaminer, I.},
  title = {High-harmonic generation driven by quantum light},
  journal = {Nat. Phys.},
  volume = {19},
  pages = {1689},
  year = {2023},
  doi = {10.1038/s41567-023-02127-y}
}

@article{EvenTzur2024HHG,
  author = {Even Tzur, Matan and Birk, Michael and Gorlach, Alexey and Kaminer, Ido and Kr{\"u}ger, Michael and Cohen, Oren},
  title = {Generation of squeezed high-order harmonics},
  journal = {Phys. Rev. Research},
  volume = {6},
  number = {3},
  pages = {033079},
  year = {2024},
  doi = {10.1103/PhysRevResearch.6.033079}
}

@article{Rasputnyi2024,
  author = {Rasputnyi, A. and Chen, Z. and Birk, M. and Cohen, O. and Kaminer, I. and Kr{\"{u}}ger, M. and Seletskiy, D. and Chekhova, M. and Tani, F.},
  title = {High-harmonic generation by a bright squeezed vacuum},
  journal = {Nat. Phys.},
  volume = {20},
  pages = {1960},
  year = {2024},
  doi = {10.1038/s41567-024-02659-x}
}

@article{Lemieux2025,
  author = {Lemieux, S. and Jalil, S. A. and Purschke, D. N. and Boroumand, N. and Hammond, T. J. and Villeneuve, D. and Naumov, A. and Brabec, T. and Vampa, G.},
  title = {Photon bunching in high-harmonic emission controlled by quantum light},
  journal = {Nat. Photonics},
  volume = {19},
  pages = {767},
  year = {2025},
  doi = {10.1038/s41566-025-01673-6}
}

@article{Lyu2026Quantum,
  author  = {Lyu, Zijian and Sun, Fengxiao and Yi, Sili and Li, Jingze and Liu, Haodong and He, Qiongyi and Gong, Qihuang and Ivanov, Misha and Liu, Yunquan},
  title   = {Quantum high-harmonic generation with entangled photon pairs},
  journal = {Advanced Photonics},
  year    = {2026},
  volume  = {9},
  number  = {1},
  pages   = {016001},
  doi     = {10.1117/1.AP.9.1.016001}
}

@article{Benea2016,
  author = {Benea-Chelmus, I.-C. and Bonzon, C. and Maissen, C. and Scalari, G. and Beck, M. and Faist, J.},
  title = {Subcycle measurement of intensity correlations in the terahertz frequency range},
  journal = {Phys. Rev. A},
  volume = {93},
  pages = {043812},
  year = {2016},
  doi = {10.1103/PhysRevA.93.043812}
}

@article{Benea2019,
  author = {Benea-Chelmus, I.-C. and Settembrini, F. F. and Scalari, G. and Faist, J.},
  title = {Electric field correlation measurements on the electromagnetic vacuum state},
  journal = {Nature},
  volume = {568},
  pages = {202},
  year = {2019},
  doi = {10.1038/s41586-019-1083-9}
}

@article{Benea2025,
  author = {Benea-Chelmus, I.-C. and Faist, J. and Leitenstorfer, A. and Moskalenko, A. S. and Pupeza, I. and Seletskiy, D. V. and Vodopyanov, K. L.},
  title = {Electro-optic sampling of classical and quantum light},
  journal = {Optica},
  volume = {12},
  pages = {546},
  year = {2025},
  doi = {10.1364/OPTICA.544333}
}

@article{Wang2026THz,
  author={Wang, Yi-Ben and Ding, Zhuang-Wei and Ciappina, Marcelo F. and Bian, Xue-Bin},
  title={Broadband quantum terahertz wave generation in laser-induced plasmas},
  journal={Phys. Rev. A}, volume={113}, pages={L021501}, year={2026},
  doi={10.1103/nssq-kk2g}
}

@article{Bass1962,
  author = {Bass, M. and Franken, P. A. and Ward, J. F. and Weinreich, G.},
  title = {Optical rectification},
  journal = {Phys. Rev. Lett.},
  volume = {9}, pages = {446--448}, year = {1962},
  doi = {10.1103/PhysRevLett.9.446}
}

@article{Hauri2011,
  author = {Hauri, C. P. and Ruchert, C. and Vicario, C. and Ardana, F.},
  title = {Strong-field single-cycle {THz} pulses generated in an organic crystal},
  journal = {Appl. Phys. Lett.},
  volume = {99},
  pages = {161116},
  year = {2011},
  doi = {10.1063/1.3655331}
}

@article{Schneider2006,
  author = {Schneider, A. and Neis, M. and Stillhart, M. and Ruiz, B. and Khan, R. U. A. and G{\"{u}}nter, P.},
  title = {Generation of terahertz pulses through optical rectification in organic {DAST} crystals: theory and experiment},
  journal = {J. Opt. Soc. Am. B},
  volume = {23},
  pages = {1822},
  year = {2006},
  doi = {10.1364/JOSAB.23.001822}
}

@article{Schneider2006OE,
  author = {Schneider, A. and Stillhart, M. and G{\"u}nter, P.},
  title = {High efficiency generation and detection of terahertz pulses using laser pulses at telecommunication wavelengths},
  journal = {Opt. Express},
  volume = {14},
  pages = {5376},
  year = {2006},
  doi = {10.1364/OE.14.005376}
}

@article{Zhang1992,
  author = {Zhang, X.-C. and Ma, X. F. and Jin, Y. and Lu, T.-M. and Boden, E. P. and Phelps, P. D. and Stewart, K. R. and Yakymyshyn, C. P.},
  title = {Terahertz optical rectification from a nonlinear organic crystal},
  journal = {Appl. Phys. Lett.},
  volume = {61},
  pages = {3080--3082},
  year = {1992},
  doi = {10.1063/1.107968}
}

@article{Han2000,
  author = {Han, P. Y. and Tani, M. and Pan, F. and Zhang, X.-C.},
  title = {Use of the organic crystal {DAST} for terahertz beam applications},
  journal = {Opt. Lett.},
  volume = {25},
  pages = {675--677},
  year = {2000},
  doi = {10.1364/OL.25.000675}
}

@article{Jiang1998,
  author = {Jiang, Z. and Zhang, X.-C.},
  title = {Electro-optic measurement of {THz} field pulses with a chirped optical beam},
  journal = {Appl. Phys. Lett.},
  volume = {72},
  pages = {1945--1947},
  year = {1998},
  doi = {10.1063/1.121231}
}

@article{Wu1995,
  author = {Wu, Q. and Zhang, X.-C.},
  title = {Free-space electro-optic sampling of terahertz beams},
  journal = {Appl. Phys. Lett.},
  volume = {67}, pages = {3523--3525}, year = {1995},
  doi = {10.1063/1.114909}
}

@article{Minami2013,
  author = {Minami, Y. and Hayashi, Y. and Takeda, J. and Katayama, I.},
  title = {Single-shot measurement of a terahertz electric-field waveform using a reflective echelon mirror},
  journal = {Appl. Phys. Lett.},
  volume = {103},
  pages = {051103},
  year = {2013},
  doi = {10.1063/1.4817011}
}

@article{Sun2009,
  author = {Sun, J. H. and Gallacher, J. G. and Brussaard, G. J. H. and Lemos, N. and Issac, R. and Huang, Z. X. and Dias, J. M. and Jaroszynski, D. A.},
  title = {Electro-optic measurement of terahertz pulse energy distribution},
  journal = {Rev. Sci. Instrum.},
  volume = {80}, pages = {113103}, year = {2009}, doi = {10.1063/1.3245342}
}

@article{LloydHughes2025,
  author = {Lloyd-Hughes, J. and Chopra, N. and Deveikis, J. and Pandya, R. and Woolley, J.},
  title = {A Tutorial on {THz} Pulse Analysis: Accurate Retrieval of Pulse Arrival Times, Spectral Energy Density and Absolute Spectral Phase},
  journal = {J. Infrared Millim. Terahertz Waves},
  volume = {46}, pages = {34}, year = {2025}, doi = {10.1007/s10762-025-01052-w}
}

@article{Sharapova2018,
  author = {Sharapova, P. R. and Tikhonova, O. V. and Lemieux, S. and Boyd, R. W. and Chekhova, M. V.},
  title = {Bright squeezed vacuum in a nonlinear interferometer: Frequency and temporal {Schmidt}-mode description},
  journal = {Phys. Rev. A},
  volume = {97},
  pages = {053827},
  year = {2018},
  doi = {10.1103/PhysRevA.97.053827}
}

@article{Gollner2021,
  author = {Gollner, C. and Shalaby, M. and Brodeur, C. and Astrauskas, I. and Jutas, R. and Constable, E. and Bergen, L. and Baltu{\v{s}}ka, A. and Pug{\v{z}}lys, A.},
  title = {Highly efficient {THz} generation by optical rectification of mid-{IR} pulses in {DAST}},
  journal = {APL Photonics},
  volume = {6},
  pages = {046105},
  year = {2021},
  doi = {10.1063/5.0037235}
}

@article{Kern2026,
  author = {Kern, Y. and Nisim, I. and Birk, M. and Rasputnyi, A. and Behar, D. and Chen, Z. and Kaminer, I. and Sidorenko, P. and Cohen, O. and Kr{\"{u}}ger, M.},
  title = {Single-shot pulse retrieval of femtosecond bright squeezed vacuum},
  journal = {Optica},
  volume = {13},
  pages = {395},
  year = {2026},
  doi = {10.1364/OPTICA.580767}
}

@article{Matsunaga2013Higgs,
  author = {Matsunaga, R. and Hamada, Y. I. and Makise, K. and Uzawa, Y. and Terai, H. and Wang, Z. and Shimano, R.},
  title = {{Higgs} amplitude mode in the {BCS} superconductors {Nb$_{1-x}$Ti$_x$N} induced by terahertz pulse excitation},
  journal = {Phys. Rev. Lett.},
  volume = {111},
  pages = {057002},
  year = {2013},
  doi = {10.1103/PhysRevLett.111.057002}
}

@article{Manceau2019Pareto,
  author = {Manceau, M. and Spasibko, K. {\relax Yu}. and Leuchs, G. and Filip, R. and Chekhova, M. V.},
  title = {Indefinite-mean {Pareto} photon distribution from amplified quantum noise},
  journal = {Phys. Rev. Lett.},
  volume = {123},
  pages = {123606},
  year = {2019},
  doi = {10.1103/PhysRevLett.123.123606}
}

@article{Moskalenko2015VacuumEOS,
  author = {Moskalenko, A. S. and Riek, C. and Seletskiy, D. V. and Burkard, G. and Leitenstorfer, A.},
  title = {Paraxial theory of direct electro-optic sampling of the quantum vacuum},
  journal = {Phys. Rev. Lett.},
  volume = {115},
  pages = {263601},
  year = {2015},
  doi = {10.1103/PhysRevLett.115.263601}
}

@article{Glauber1963PhotonCorrelations,
  author = {Glauber, R. J.},
  title = {Photon correlations},
  journal = {Phys. Rev. Lett.},
  volume = {10},
  pages = {84},
  year = {1963},
  doi = {10.1103/PhysRevLett.10.84}
}

@article{Asai2021,
  author = {Asai, Gaku and Hata, Daiki and Harada, Shintaro and Kasai, Tatsuki and Arashida, Yusuke and Katayama, Ikufumi},
  title = {High-throughput terahertz spectral line imaging using an echelon mirror},
  journal = {Opt. Express},
  volume = {29},
  number = {3},
  pages = {3515--3523},
  year = {2021},
  doi = {10.1364/OE.413802}
}

@article{Zhang2024,
  author = {Zhang, Huasheng and Llombart, Nuria and Bueno, Juan and Freni, Angelo and Neto, Andrea},
  title = {Time-Domain Equivalent Circuits for the Link Modeling Between Pulsed Photoconductive Sources and Receivers},
  journal = {IEEE Transactions on Terahertz Science and Technology},
  volume = {14},
  number = {3},
  pages = {311--326},
  year = {2024},
  doi = {10.1109/tthz.2024.3364768}
}

@article{Roelofs2017,
  author = {Roelofs, Freek and Johnson, Michael D. and Shiokawa, Hotaka and Doeleman, Sheperd S. and Falcke, Heino},
  title = {Quantifying Intrinsic Variability of {Sagittarius A*} Using Closure Phase Measurements of the {Event Horizon Telescope}},
  journal = {Astrophys. J.},
  volume = {847},
  number = {1},
  pages = {55},
  year = {2017},
  doi = {10.3847/1538-4357/aa8455}
}

@article{Brown2021,
  author = {Brown, Nathan P. and Grauer, Samuel J. and Deibel, Jason A. and Walker, Mitchell L. R. and Steinberg, Adam M.},
  title = {Bayesian framework for {THz-TDS} plasma diagnostics},
  journal = {Opt. Express},
  volume = {29},
  number = {4},
  pages = {4887--4901},
  year = {2021},
  doi = {10.1364/OE.417396}
}

@misc{GholamMirzaei2026,
  author = {Gholam-Mirzaei, S. and Weil, M. T. and Purschke, D. N. and Kowalczyk, K. M. and Staudte, A. and Villeneuve, D. M. and Corkum, P. B. and Lundeen, J. S. and Hammond, T. J. and Vampa, G.},
  title = {Sub-cycle metrology of bright quantum light},
  year = {2026},
  eprint = {2608.16027},
  archivePrefix = {arXiv}
}

\end{document}